\documentclass[sigconf,nonacm]{acmart}

\usepackage{booktabs}
\usepackage{array}
\usepackage{tabularx}

\newenvironment{prompttext}%
  {\par\smallskip\begingroup\small\ttfamily\raggedright\setlength{\parindent}{0pt}%
   \setlength{\parskip}{0.5\baselineskip}}%
  {\par\endgroup\smallskip}

\begin{document}

\title{Biolab at TREC 2026 RAG Track: Evidence Preparation and Generator Choice After Retrieval}

\author{Yun Wang}
\authornote{ORCID: \href{https://orcid.org/0000-0002-2441-4182}{0000-0002-2441-4182}}
\orcid{0000-0002-2441-4182}
\affiliation{%
  \institution{University of Ljubljana, Faculty of Computer and Information Science}
  \city{Ljubljana}
  \country{Slovenia}}
\email{yun.wang@fri.uni-lj.si}

\begin{abstract}
TREC RAG 2026 asks for long-form answers to persona-rich narratives over whole web documents. Many
pipelines prepare the retrieved evidence before generation, for example by extracting claims, but
whether such preparation can make up for a weaker generator is not known. Here, with retrieval and
reranking fixed, we cross two generators, GPT-5.6 Terra and Gemma~4 31B, with two inputs, the reranked
documents and claims extracted from them, and compare the answers pairwise with an LLM judge. With
either generator the answer written from claims is preferred, by a similar margin,
but claims do not make up for the weaker generator: GPT-5.6 Terra
on documents beats Gemma~4 31B on claims on 116 of 119 narratives. We also find that no judge we tested is the most order-consistent on both of two close comparisons. Our submitted run, GPT-5.6 Terra
writing from claims, has the highest nugget coverage of any evaluated run on the 25 narratives with
nuggets written by NIST assessors. Our code will be available at
\url{https://github.com/fulaibaowang/trec-rag}.
\end{abstract}

\maketitle

\section{Introduction}
\label{sec:intro}
Retrieval-augmented generation (RAG) grounds a language model's answer in retrieved
evidence~\cite{lewis2020rag}. In long-form synthesis~\cite{sharma2025researchrubrics}, the
generator reads many documents and writes an answer of several paragraphs, so the steps between
retrieval and generation also shape the answer. Many generation pipelines add such steps.
GINGER~\cite{lajewska2025ginger}, for example, extracts claims from the retrieved text, groups them
into facets, ranks and summarises the facets, and only then writes the answer, in order to maximise
the coverage of the facts a request needs. It scores well on nuggets, but its analysis swaps each component for an alternative, so it does not show which step contributes
most, or whether the answers improve overall.

Evaluating such answers is itself difficult. Nugget scoring and citation support ask whether an answer
contains the facts a request needs and whether its citations hold~\cite{pradeep2025nuggets,thakur2025support}. An answer can satisfy both and still serve its reader poorly, for example when it lists facts
without weighing them, or gives a briefing where a piece of writing was requested. A preference judgment takes the answer
as a whole~\cite{zheng2023judging,chiang2024chatbot}; on search-augmented answers, nugget scores
correlate with human preference in arena battles~\cite{sharifymoghaddam2025arenanuggets}. TREC RAG
2026 uses all three: arena battles, nugget scoring and citation support.

It is less clear what makes one answer preferred over another. A system can be improved at its
generator or at the pipeline that prepares the generator's input. TREC RAG 2026 retrieves whole web
documents from ClimbMix-400b, and much of what the generator reads therefore does not bear on the
request. Claim extraction, a common pipeline step, aims to keep only what bears on the request, so the
generator reads less noise and more evidence fits its
context~\cite{xu2024recomp,chen2024densex,lajewska2025ginger}. However, a claim cut from its
document can lose qualifiers and the links between facts. The input can also partly compensate for
generator size: a larger retrieval corpus can match some of the gain from a larger
generator~\cite{ning2026lessllm}. We ask whether preparing the evidence can make
up for a weaker generator. To answer it, we hold retrieval and reranking fixed and vary only the
stages after them, so that two answers differ only in what the generator reads or in the generator
itself, and never in which documents were found.

We cross two generators, the frontier model GPT-5.6 Terra and Gemma~4 31B, a strong open-weight
model a step below it, with two inputs, the reranked documents and claims extracted from them, and
compare the answers pairwise with an LLM judge. In these comparisons, changing the generator shifts
preference far more than changing the input. Claims help both generators by about the same margin,
but they do not make up for the weaker one. Grouping the claims into
facets makes no clear difference. A prompt that asks for a briefing helps far more on narratives that
ask for advice than on those that ask for a piece of writing. Our submission S1 combines the frontier
generator, claims and that prompt.

\section{Task}
\label{sec:task}

\begin{figure*}[t]
  \centering
  \includegraphics[width=0.85\textwidth]{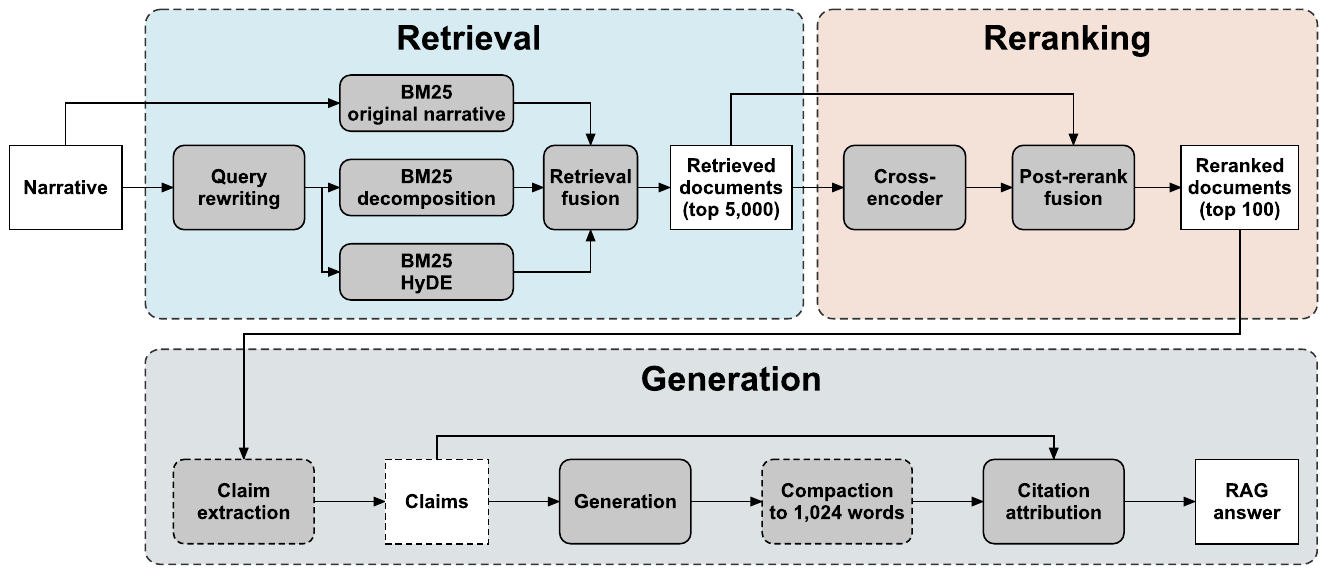}
  \caption{System design. BM25 runs on the original narrative and on two rewrites of it. The cross-encoder box stands for two stages, the top
  5{,}000 and then the top 1{,}000; post-rerank fusion combines its ranking with the retrieved one.
  Dashed boxes are steps not every system has: generation can read the reranked documents directly,
  and compaction is applied only in S1.}
  \label{fig:pipeline}
\end{figure*}

\paragraph{Corpus.}
ClimbMix-400b~\cite{diao2025climb}, a web corpus built for language-model pretraining. The retrieval
unit is a whole document: the top 100 documents we retrieve for each narrative (11{,}900 in all)
run from 400 to 487{,}000 characters (median 3{,}900). The organizers host a BM25 index, behind a Pyserini~\cite{lin2021pyserini} REST API.

\paragraph{Narratives.}
The 119 test narratives (median 85 words) serve both tasks and come from two sources. 82 are
TREC narratives, written from a persona and asking what to
prioritise or how to weigh options. The other
37 are prompts taken word for word from ResearchRubrics~\cite{sharma2025researchrubrics}, which
ask for a specific piece of writing.

\paragraph{Tasks.}
In RAG, a system returns a cited answer of at most 1{,}024 words; it is scored by arena battles, nugget rubric scoring and citation support;
Appendix~\ref{sec:official} gives our battle and nugget scores. In R, it returns the documents it predicts are relevant, at a depth
chosen per narrative, scored by set precision, set recall and nugget gain. The organizers' baseline
RAG run, which we compare against, reranks the BM25 top 1{,}000 with Qwen3-Reranker-8B and then
FIRST~\cite{reddy2024first} with Qwen3-8B, and GPT-5.6 Sol writes the answer from the top
100 with the baseline prompt the organizers publish with this run, written for their
Ragnar\"ok-style generator~\cite{pradeep2025ragnarok}
(\url{https://github.com/TREC-RAG/trec-rag-data}, commit \texttt{be206c5}).

\section{Systems}
\label{sec:systems}

Below we describe the shared pipeline, the settings varied in our experiments, and the submitted
runs.

\subsection{Shared pipeline}
\label{sec:pipeline}
\begin{table*}[t]
  \caption{Settings compared in our experiments. The main study crosses the two generation settings;
  each technical choice behind S1 is settled by one comparison, with everything else fixed. Each
  setting is named by the stage in Figure~\ref{fig:pipeline} it belongs to. Retrieval and reranking
  are fixed.}
  \label{tab:variants}
  \small
  \begin{tabularx}{\textwidth}{@{}>{\raggedright\arraybackslash}p{0.13\textwidth}>{\raggedright\arraybackslash}p{0.17\textwidth}>{\raggedright\arraybackslash}X>{\raggedright\arraybackslash}p{0.17\textwidth}>{\raggedright\arraybackslash}p{0.06\textwidth}@{}}
    \toprule
    Stage & Setting & Compared & Used in S1 & Results \\
    \midrule
    \multicolumn{5}{@{}l}{\emph{Main study}} \\
    Generation & input & claims / reranked documents & claims & \S\ref{sec:generator} \\
    & model & Gemma~4 31B / GPT-5.6 Terra & GPT-5.6 Terra & \S\ref{sec:generator} \\
    \midrule
    \multicolumn{5}{@{}l}{\emph{Technical choices}} \\
    Generation & prompt & baseline / ours & ours & \S\ref{sec:s1} \\
    Claim extraction & model & Llama~3.3 70B / Gemma~4 31B & Gemma~4 31B & \S\ref{sec:claims} \\
    & characters read per document & 4{,}000 / 4{,}000 merged with 16{,}000 & merged & \S\ref{sec:claims} \\
    Facets$^{\dagger}$ & organisation & claims / facets & claims & \S\ref{sec:facets} \\
    \bottomrule
  \end{tabularx}

  \smallskip
  \noindent\footnotesize $^{\dagger}$ S2 only, between claim extraction and generation; not drawn in Figure~\ref{fig:pipeline}.
\end{table*}

Figure~\ref{fig:pipeline} shows the system design. Retrieval and reranking are the same in all
our systems. The systems differ in what happens to the reranked documents next, in claim
extraction and generation, and these two stages are what our experiments vary.
Appendix~\ref{sec:models} lists the language models of these
stages with their decoding settings.

\paragraph{Retrieval and reranking (fixed).}
These stages follow our earlier pipelines for biomedical literature
retrieval~\cite{wang2026bioasq14b,wang2026dictycite}, with BM25 as the only first stage. Gemma~4 31B
rewrites the narrative twice, as a query decomposition and as a HyDE-style~\cite{gao2023hyde} lexical expansion~\cite{wang2023query2doc}; BM25
retrieves for the narrative and for both rewrites from the hosted Pyserini API, and the three
rankings are fused with RRF~\cite{cormack2009rrf}. Two cross-encoders rerank: BAAI/bge-reranker-v2-m3 the top
5{,}000, then BAAI/bge-reranker-v2-gemma its top 1{,}000. The smaller model screens the pool so that the larger, slower one scores only 1{,}000
documents. Post-rerank fusion combines the reranker ranking with the retrieved ranking by weighted
RRF at BM25 weight 0.2, the setting of our earlier pipeline~\cite{wang2026bioasq14b}, checked on
the 2025 TREC RAG test set and not tuned further.
The top 100 documents go on to the next stage.

\paragraph{Claim extraction and generation (varied).}
An LLM extracts claims from each of the 100 documents, and a generator writes the answer, from the
claims or directly from the documents.

\paragraph{Submission steps.}
Compaction and citation attribution are needed to meet the task's length cap and citation
requirement. We do not study them in this note.

\subsection{Variants}
\label{sec:variants}
Table~\ref{tab:variants} lists the settings we vary. Each is compared head to head, with everything
else held fixed, and they fall into two groups.

\paragraph{Main study.}
The main study crosses two settings of the generation stage.

\emph{Input.} The generator reads either the reranked documents, the first 1{,}000 words of
each of the top 100, up to 72{,}000 in all, or claims extracted from them. A claim is one short, self-contained
sentence stating a single fact from the document that bears on the narrative
(Appendix~\ref{sec:prompts} gives the prompt).
Gemma~4 31B extracts the claims from up to the
first 16{,}000 characters of each document ($\approx$2{,}500 words), keeping also the claims of a
first 4{,}000-character pass that the longer one misses (Section~\ref{sec:claims}). The claims are
shorter than the documents input but are drawn from more of each long document. The documents
input leaves 27\% of the documents incomplete and carries 52\% of the retrieved text, whereas claim
extraction leaves 10\% incomplete and reads 71\%. Documents under 1{,}000 words are read
whole by both.

\emph{Generator.} GPT-5.6 Terra, a frontier model, or Gemma~4 31B, a strong open-weight model a
step below it.

All four combinations use the organizers' baseline prompt (Section~\ref{sec:task}), adapted only
so that it asks for a single prose answer and fits documents and claims alike.

\paragraph{Technical choices.}
Four further settings concern only the submitted systems. Our prompt
replaces the baseline prompt in S1. The extractor model and the characters read
per document decide which claims S1 and S2 generate from, and S2 generates
from facets of its claims. Compaction and citation attribution are not
compared.

\subsection{Submitted runs}
\label{sec:runs}
S1, S2, R1 and R2 are the official runs \texttt{dictywrite-1}, \texttt{dictywrite-2},
\texttt{dictywrite-r1} and \texttt{dictywrite-r2}. Appendix~\ref{sec:models} gives the model
behind each step below.
\subsubsection{S1}
GPT-5.6 Terra generating from the Gemma~4 31B claims of Section~\ref{sec:variants}, with our
prompt. Answers over 1{,}024 words are compacted below the cap by a second LLM call. Each sentence
cites up to three of the source documents of the claims it uses; the citations are then verified,
and unsupported ones dropped.

\subsubsection{S2}
S2 departs from the shared design in more than the settings of Table~\ref{tab:variants}.
Gemma~4 31B generates from claims extracted by Llama~3.3 70B from the first 4{,}000 characters of
each document. Between claim extraction and generation, S2 adds a facet step following
GINGER~\cite{lajewska2025ginger}: claims are clustered by similarity, each cluster of two or more claims is
summarised into one facet, and single claims pass through unchanged. Llama~3.3 70B writes the summaries. The answer is
written from the facets and then rewritten into self-contained sentences of one claim each; answers
still over the cap are trimmed at the tail. Citations go from each sentence's facet to its member
claims and their source documents, and are then verified.

\subsubsection{R runs}
Each R run is the reranked top 100 (Fig.~\ref{fig:pipeline}) minus the documents claim extraction
found nothing in: R1 uses the Gemma~4 31B claims (94 documents per narrative on average, 20 to 100),
R2 the Llama~3.3 70B claims (96, 65 to 100).

\section{Evaluation Methods}
\label{sec:evalmethods}

We compare systems pairwise, as the track's arena does, with an LLM judge in place of the human
assessors.

\subsection{Arena protocol}
The judge reads a narrative and two answers, with RAGDoll's judge prompt~\cite{ragdoll}, and says
which answer is better or that they tie. A judge tends to favour one position~\cite{zheng2023judging}, so every narrative
is judged in both orders, 238 battles per comparison. A narrative is a win (W) or a loss (L) only
when both orders agree, and a tie (T) otherwise; where each order on its own favours a different
system, we call the comparison order-sensitive. A comparison's battle score is the share of its battles the
first-named system wins, a tie counting half: 0.5 is no preference, 1 a win in every battle.
Intervals are 95\% narrative-bootstrap.

\subsection{Judge}
\label{sec:judge}
Our system comparisons are judged by Gemma~4 31B. We compared seven open-weight judges on three
pairs of systems, with every narrative judged in both orders (Table~\ref{tab:judges}). In the easy
pair one system is clearly better, and every judge names it in both orders on almost every narrative. In the two hard pairs
the systems are close. On the first, Gemma~4 31B, Kimi~K2.6, GLM-5.2 and Qwen3.6 27B keep the same
winner on more than half of the narratives, the other three on fewer, mostly by picking whichever
answer is shown first. We ran only these four on the second hard pair, where they differ more:
Kimi~K2.6 keeps the same winner almost always, whereas Gemma~4 31B and Qwen3.6 27B often pick
whichever answer is shown second. None of the four is the most consistent on both hard pairs. Kimi~K2.6 and
GLM-5.2 come from model families outside all of our generators; we
keep Gemma~4 31B, with which our systems were developed.

\begin{table}[!htb]
  \caption{Judges on three pairs of systems. Share of narratives (\%) by outcome when each is judged
  twice with the answers swapped. Easy pair: Gemma~4 31B with the baseline prompt against the
  organizers' baseline (117 narratives). First hard pair: two GPT-5.6 Terra systems that differ only
  in the generation prompt (118). Second hard pair: GPT-5.6 Terra against Gemma~4 31B with answers
  of similar length, on TREC RAG 2025 narratives (154 narrative--input pairs). RAGDoll judge prompt
  at commit \texttt{78f7958}, for the second hard pair \texttt{1f06719}. Tie: the judge calls a tie
  in at least one order.}
  \label{tab:judges}
  \small
  \begin{tabular}{@{}lrrrr@{}}
    \toprule
    & same & first shown & second shown & \\
    Judge & winner & wins twice & wins twice & tie \\
    \midrule
    \multicolumn{5}{@{}l}{\emph{Easy pair}} \\
    Gemma~4 31B           & 99.1  & 0.9  & 0.0  & 0.0 \\
    GLM-5.2               & 99.1  & 0.9  & 0.0  & 0.0 \\
    Kimi~K2.6             & 100.0 & 0.0  & 0.0  & 0.0 \\
    Qwen3.6 27B           & 98.3  & 0.0  & 0.9  & 0.9 \\
    Qwen3-235B            & 100.0 & 0.0  & 0.0  & 0.0 \\
    Qwen3-235B, thinking  & 99.1  & 0.9  & 0.0  & 0.0 \\
    DeepSeek-R1           & 99.1  & 0.9  & 0.0  & 0.0 \\
    \midrule
    \multicolumn{5}{@{}l}{\emph{First hard pair}} \\
    Gemma~4 31B           & 72.9 & 5.9  & 20.3 & 0.8 \\
    GLM-5.2               & 75.4 & 5.1  & 9.3  & 10.2 \\
    Kimi~K2.6             & 63.6 & 4.2  & 22.0 & 10.2 \\
    Qwen3.6 27B           & 56.8 & 0.0  & 19.5 & 23.7 \\
    Qwen3-235B            & 46.6 & 39.0 & 2.5  & 11.9 \\
    Qwen3-235B, thinking  & 44.1 & 52.5 & 3.4  & 0.0 \\
    DeepSeek-R1           & 23.7 & 71.2 & 0.0  & 5.1 \\
    \midrule
    \multicolumn{5}{@{}l}{\emph{Second hard pair}} \\
    Gemma~4 31B           & 55.8 & 1.9  & 32.5 & 9.7  \\
    Kimi~K2.6             & 90.9 & 0.6  & 1.9  & 6.5  \\
    GLM-5.2               & 64.3 & 1.9  & 9.7  & 24.0 \\
    Qwen3.6 27B           & 37.0 & 1.3  & 50.0 & 11.7 \\
    \bottomrule
  \end{tabular}
\end{table}

\paragraph{Repeatability.}
A judgment on a hard pair is not fully repeatable: judged again in the same order, the four judges
repeat 73--85\% of their judgments (Table~\ref{tab:judgerepeat}). Order consistency varies as well: over four passes on
this pair, Gemma~4 31B names the same winner in both orders on 72.6--81.2\% of narratives, so differences of a few points between judges are
within the variation of a single judge.

\begin{table}[!htb]
  \caption{First hard pair of Table~\ref{tab:judges}, by battle (\%). Re-run: the same order judged
  again, same judgment; for Gemma~4 31B, pooled over all pairs of four passes. Gemma: the judgment of
  Gemma~4 31B on the same battle.}
  \label{tab:judgerepeat}
  \small
  \begin{tabular}{@{}lrr@{}}
    \toprule
    Judge & re-run & Gemma \\
    \midrule
    Gemma~4 31B           & 84.5 & --- \\
    GLM-5.2               & 81.4 & 76.7 \\
    Kimi~K2.6             & 73.7 & 75.4 \\
    Qwen3.6 27B           & 72.9 & 68.6 \\
    Qwen3-235B            & ---          & 60.6 \\
    Qwen3-235B, thinking  & ---          & 60.2 \\
    DeepSeek-R1           & ---          & 51.7 \\
    \bottomrule
  \end{tabular}
\end{table}

\paragraph{Self-preference.}
Gemma~4 31B also generates some of our systems and extracts the claims, so it could favour its own
output. On the second hard pair it does: where it names the same winner in both orders, it picks its
own answer about half the time, Kimi~K2.6 and GLM-5.2 almost never. In this note, self-preference
is unlikely to matter. Gemma~4 31B's own answers lose almost every battle against GPT-5.6 Terra and
the organizers' baseline, so a bias towards them could only make those losses smaller. Where Gemma~4
31B's answers are compared with each other, from claims against from documents, Qwen3.6 27B, from
another model family, prefers the answers from claims nearly as often as Gemma~4 31B does (battle score 0.65 against 0.71).

\paragraph{Judge prompt version.}
The easy and the first hard pair were judged with RAGDoll's judge prompt at commit
\texttt{78f7958}; our results use the current judge prompt (\texttt{1f06719}), which adds criteria for the requested format and for
directness and a stricter tie rule. Re-judged with it, every comparison keeps its direction and the
largest battle-score change is 0.04 (S1 against the baseline run), but more close narratives end in a tie. Gemma~4 31B remains
more order-consistent than Qwen3.6 27B: on claims against documents it names the same winner
in both orders on 63\% of narratives, Qwen3.6 27B on 40\%.

\section{Results on 2026}
\label{sec:results}

We first cross the generator with the input, then follow the study to the submitted system, and
finally ask why the answer from claims is preferred.

\subsection{Claims help either generator but do not replace the stronger one}
\label{sec:generator}
\begin{figure}[!htb]
  \includegraphics[width=\columnwidth]{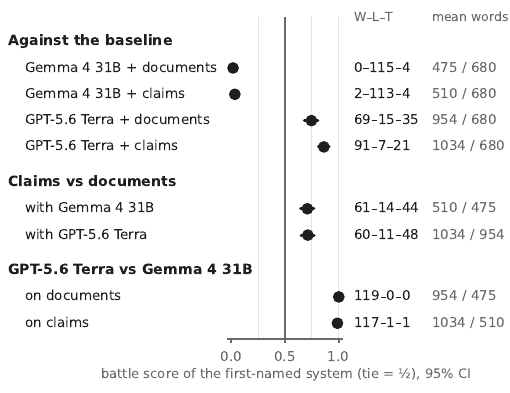}
  \caption{Generator $\times$ evidence on the baseline prompt. Battle score of the first-named system:
  its share of the 238 battles (119 narratives in both orders), a tie counting half, with a 95\%
  narrative-bootstrap interval. Claims are extracted by Gemma~4 31B in every row;
  the named model generates the answer. W: the first-named system wins in both orders; L: it loses in both;
  T (tie): every other narrative, i.e.\ the two orders disagree or the judge calls a tie in either.
  Mean words: first-named / second system, as generated, before any length control.}
  \label{fig:arena}
\end{figure}

Figure~\ref{fig:arena} crosses the two generators with the two inputs,
all on the baseline prompt. Each of the four
systems is compared with the organizers' baseline, and each pair that
differs in one setting is compared head to head.

\paragraph{Claims help with either generator.}
With the generator held fixed, the answer written from claims wins far more narratives than it loses
against the answer written from documents, by about the same battle score for both generators
(Figure~\ref{fig:arena}, claims vs documents).

\paragraph{Claims do not make up for the generator.}
Against the baseline, both Gemma~4 31B systems lose on almost every narrative and both GPT-5.6 Terra
systems win on most. Head to head, GPT-5.6 Terra beats Gemma~4 31B 119--0--0 with documents
and 117--1--1 with claims. The direct test, the weaker generator on claims against the stronger generator
on documents, goes the same way: GPT-5.6 Terra with documents beats Gemma~4 31B with claims
116--0--3 (W--L--T).

\paragraph{Length.}
GPT-5.6 Terra's answers are about twice as long as
Gemma~4 31B's, so the generator comparison confounds capability with length. Answers from claims
are longer than answers from documents by about 35 words with Gemma~4 31B (510 against 475) and 80
with GPT-5.6 Terra (1{,}034 against 954), so GPT-5.6 Terra's answers from claims exceed the
1{,}024-word cap. Gemma~4 31B's pair stays under it, and there claims are preferred 61--14--44.

\subsection{From the study to the submitted system}
\label{sec:s1}
S1 is GPT-5.6 Terra with claims (Figure~\ref{fig:arena}) with our prompt in place of the baseline
prompt, and its answers compacted to the 1{,}024-word cap. The design change is the prompt;
compaction meets the cap and is not compared on its own. Table~\ref{tab:prompt} gives two
comparisons with the baseline, on all narratives and by source.

Our prompt (Appendix~\ref{sec:prompts}) asks for a briefing with a fixed structure, dense with
facts, in a set voice and length.
The first row tests the prompt alone: Gemma~4 31B generates from documents with each prompt. Our
prompt sets a length target (810--840 words) where the baseline prompt only caps the answer, and the
answers average 620 and 440 words (a separate generation that reads the whole top 100, as the
baseline run does), so the row measures the prompt as used, including its effect on length. The second row is S1 as submitted (971 words) against the organizers' baseline run.

\begin{table}[!htb]
  \caption{Our prompt against the baseline, W--L--T, on all narratives and by source.
  Our prompt vs baseline prompt: Gemma~4 31B generating from documents with
  each. S1 vs baseline run: S1 as submitted against the organizers' baseline RAG run.}
  \label{tab:prompt}
  \small
  \begin{tabular}{@{}lrrr@{}}
    \toprule
    & All & TREC & ResearchRubrics \\
    Comparison & 119 & 82 & 37 \\
    \midrule
    Our prompt vs baseline prompt & 92--10--17 & 75--2--5 & 17--8--12 \\
    S1 vs baseline run            & 76--8--35  & 58--0--24 & 18--8--11 \\
    \bottomrule
  \end{tabular}
\end{table}

Both win on most TREC narratives but by a much smaller margin on the ResearchRubrics narratives,
suggesting that a briefing suits a narrative asking for advice better than one asking for a piece
of writing.
Comparisons between two of our own systems differ far less by source: the answer from
claims scores 0.73 against the answer from documents on the TREC narratives and 0.66
on the ResearchRubrics narratives, with either generator, a gap within the uncertainty of 37
narratives.

In the official evaluation, which covers only the 82 TREC narratives, S1 has the higher battle
rating of our two runs in both batches, and on the batch-2 nuggets written by NIST assessors it
scores the highest of any evaluated run
(Appendix~\ref{sec:official}).

\subsection{Why the answer from claims is preferred remains open}
\label{sec:why}
\paragraph{Noise.}
The usual case for extraction is that it removes text that does not bear on the narrative, so the
generator reads a focused context~\cite{xu2024recomp}. If the weaker generator is less able to ignore
irrelevant text, it might gain more. We see no such difference;
the two generators' battle scores for the answer from claims differ by +0.00 $[-0.09, +0.10]$.

\paragraph{Self-preference.}
Gemma~4 31B extracts the claims and judges every battle, so the judge could prefer answers that
reuse its own wording. A judge from another model family prefers the answer from claims nearly as
often when Gemma~4 31B generates (Section~\ref{sec:judge}); the GPT-5.6 Terra pair has only the
one judge.

Our comparisons cannot identify the source of the preference. Besides being shorter and
in a different form, the claims are extracted from up to 16{,}000 characters of each document, more
than the documents input carries.

\section{Technical details}
\label{sec:technical}

Here we report the arena comparisons behind the technical choices of Table~\ref{tab:variants},
each with the generator fixed.

\subsection{Claim extraction}
\label{sec:claims}

\paragraph{Extractor.}
Our first runs extracted claims with Llama~3.3 70B.
We moved to Gemma~4 31B because its claims are stable. Re-run on the same documents at the same 4{,}000
characters, Gemma~4 31B loses 0.4\% of a document's claims; Llama~3.3 70B, re-run on a serve
configured differently from its first run, loses 14\%. An extractor that does not
reproduce itself adds noise to every comparison built on its claims. Gemma~4 31B also finds more
claims per narrative, though it more often finds nothing to extract from a document. The arena
comparisons agree. With GPT-5.6 Terra generating, and both extractors reading the same characters,
the answer from Gemma~4 31B's claims is preferred 40--10--69 (W--L--T), and with Gemma~4 31B
generating, 68--19--32.

\paragraph{Characters read per document.}
Many ClimbMix-400b documents are long: reading the first 4{,}000 characters cuts 46\% of the
top 100 documents, reading 16{,}000 only 10\%. Reading further should find evidence that the
first pages do not contain. However, a single 16{,}000-character pass does not reproduce 13\% of
the claims of the 4{,}000-character pass, and read side by side, these are distinct facts that the
longer pass does not state. The longer read is therefore a merge that keeps what the shorter read found:
every 16{,}000-character claim, plus each 4{,}000-character claim that none of them already states,
deduplicated across the narrative. We thus compare less and more extraction, the
4{,}000-character claims against the merge, which has 1.32 times as many; a single
16{,}000-character pass was not compared. More extraction is
preferred, 32--9--78 with GPT-5.6 Terra generating and 43--26--50 with Gemma~4 31B; both
comparisons are order-sensitive.

\subsection{Facets make no clear difference}
\label{sec:facets}
S2 generates from facets, following GINGER~\cite{lajewska2025ginger}. We expected facets to
help for two reasons. GINGER, which generates from facets, scores well on nuggets, one of the three
official measures, and clustering merges claims that state the same fact, so the generator reads
less repetition. Neither reason implies a better answer overall, so we tested facets directly.
Gemma~4 31B rewrites
each cluster of two or more similar claims as one statement, single claims pass unchanged, and
GPT-5.6 Terra with our prompt generates from either the claims or their facets (0.74 of the
claims' words), both built from the same Gemma~4 31B claims. Facets against claims is 15--13--91
(W--L--T) and order-sensitive, which shows no clear difference; S1 therefore generates from the
claims directly. Because the facet writer and the generator differ from those of S2, this comparison
is not an ablation of S2.

\section{Limitations}
\begin{itemize}
  \item \emph{Judge.} Our system comparisons use one LLM judge, checked by a second model family on one
  comparison. No judge is the most order-consistent on both hard pairs. None of the judges is validated against human judgments.
  \item \emph{Input coverage.} The claims are drawn from more of each document than the documents
  input carries (71\% of the retrieved text against 52\%).
  \item \emph{Length.} Answer length varies with the generator and, less, with the input; neither
  comparison controls for it.
  \item \emph{Two generators.} Too few to show how the benefit of claims changes with generator
  strength.
  \item \emph{Grounding.} We do not measure whether answers from claims are better supported by
  their citations.
  \item \emph{Cost.} Claim extraction costs one LLM call per document and pass, which we do not
  weigh against its gain.
\end{itemize}

\begin{acks}
The author thanks Bla\v{z} Zupan for helpful discussions and guidance on this work. This publication is co-funded by the European Union's Horizon Europe research and innovation
program under the Marie Sk\l{}odowska-Curie COFUND Postdoctoral Programme grant agreement
No.~101081355--SMASH, and by the Republic of Slovenia and the European Union from the European
Regional Development Fund. The author also thanks the FRIDA cluster at the University of Ljubljana for
providing the computational resources used in this work.

\emph{Disclaimer.} Co-funded by the European Union. Views and opinions expressed are however those
of the author(s) only and do not necessarily reflect those of the European Union or European
Research Executive Agency. Neither the European Union nor the granting authority can be held
responsible for them.
\end{acks}

\bibliographystyle{ACM-Reference-Format}
\bibliography{references}

\appendix

\section{Official results}
\label{sec:official}

Below are the organizers' scores for our submitted runs in the RAG and R tasks. The
released scores cover the 82 TREC narratives only, not the 37 ResearchRubrics prompts.

\subsection{RAG}
NIST assessors judged side-by-side battles on 42 narratives in two batches, and GPT-6.1 Sol scored
each answer on its own against the assessor's rubric (batch 1) or nuggets (batch 2), counting only
full support (Table~\ref{tab:official-rag}). Only each team's two priority runs were battled, and
Bradley--Terry ratings are comparable only within a batch.
On the nuggets written by NIST assessors (batch 2), S1 scores the highest of any evaluated run; on the
batch-1 rubrics it is within 0.012 of the best on vital items. It is above the median run on every measure; S2
is below S1 on every measure, by most on the automatic nuggets.

\begin{table}[h]
  \caption{Official RAG scores. Battles: wins--losses--ties of each run against other runs,
  Bradley--Terry (BT) rating fitted per batch. Rubric and nugget scores: share of vital items (V)
  and of all items (A) fully supported, as scored by GPT-6.1 Sol. Human: rubric or nuggets written by
  NIST assessors; auto: generated automatically. Median and best are over all evaluated runs.}
  \label{tab:official-rag}
  \small
  \begin{tabular}{@{}lrrrr@{}}
    \toprule
    & S1 & S2 & median & best \\
    \midrule
    \multicolumn{5}{@{}l}{\emph{Batch 1, 17 narratives}} \\
    Battles W--L--T & 88--36--23 & 84--44--31 & & \\
    BT rating & 1170 & 1130 & 1049 & 1258 \\
    Human rubric V / A & .880 / .894 & .846 / .774 & .716 / .733 & .892 / .912 \\
    \midrule
    \multicolumn{5}{@{}l}{\emph{Batch 2, 25 narratives}} \\
    Battles W--L--T & 157--57--22 & 130--61--25 & & \\
    BT rating & 1189 & 1135 & 1025 & 1262 \\
    Human nuggets V / A & .729 / .780 & .618 / .656 & .488 / .556 & .729 / .780 \\
    Auto nuggets V / A & .594 / .531 & .217 / .190 & .155 / .128 & .666 / .584 \\
    \bottomrule
  \end{tabular}
\end{table}

\subsection{Retrieval}
\label{sec:rresults}
R1 and R2 differ only in which documents claim extraction removed from the reranked top 100.
Table~\ref{tab:official-r} compares R1 with 114 runs from 27 teams. The
median mixes runs of depth 1 to 5{,}000, so it is not a same-depth comparison. At our depth of about
100, precision follows the number of relevant documents a narrative has (rank correlation 0.88), and
nugget gain needs only one supporting document per nugget, so at this depth it is near its ceiling:
13 of the 25 narratives reach 1.00 with NIST's nuggets.

\begin{table}[h]
  \caption{Official retrieval scores. Set precision and recall against UMBRELA labels (grade
  $\geq$ 2); nugget gain is the weighted share of nuggets supported by at least one submitted
  document. R2 has the same gain as R1 on every narrative.}
  \label{tab:official-r}
  \small
  \begin{tabular}{@{}lrrrrr@{}}
    \toprule
    & narratives & R1 & R2 & median & best \\
    \midrule
    Set precision & 82 & 0.509 & 0.505 & 0.350 & 0.730 \\
    Set recall & 82 & 0.223 & 0.222 & 0.100 & 0.548 \\
    Gain, NIST nuggets & 25 & 0.924 & 0.924 & 0.897 & 0.984 \\
    Gain, auto nuggets & 25 & 0.620 & 0.620 & 0.627 & 0.923 \\
    \bottomrule
  \end{tabular}
\end{table}

\section{Models}
\label{sec:models}
Table~\ref{tab:models} lists the language models of claim extraction, generation, the
submission steps and the judge. Retrieval and reranking models are named in
Section~\ref{sec:pipeline}.

\begin{table}[h]
  \caption{Language models by role. Open-weight models were served with Ollama, Kimi~K2.6 and
  GLM-5.2 (FP8 weights) with vLLM; GPT-5.6 Terra
  (snapshot 2026-07-09) was called through OpenRouter, pinned to OpenAI as provider. $T$: sampling temperature. Repeat penalty: Ollama's default, over the last
  64 tokens, applied because the model tag sets none.}
  \label{tab:models}
  \small
  \begin{tabular}{@{}lll@{}}
    \toprule
    Role & Model & Decoding \\
    \midrule
    Claim extraction & Gemma~4 31B & thinking, $T{=}0$ \\
     & Llama~3.3 70B & $T{=}0$ \\
    Facets & Llama~3.3 70B (S2) & $T{=}0$ \\
     & Gemma~4 31B (\S\ref{sec:facets}) & no thinking, $T{=}0$ \\
    Generation & Gemma~4 31B & thinking, $T{=}0$, repeat penalty 1.1 \\
     & GPT-5.6 Terra & reasoning effort medium \\
    Compaction & Cursor Composer 2.5 & default \\
    Citation check & Qwen3.6 27B (S1) & no thinking, $T{=}0$ \\
     & Gemma~4 31B (S2) & no thinking, $T{=}0$ \\
    Judge & Gemma~4 31B & thinking, $T{=}0$ \\
     & Qwen3.6 27B & thinking, $T{=}0$ \\
     & Kimi~K2.6 (\S\ref{sec:judge}) & thinking, $T{=}1.0$, top-$p$ 0.95 \\
     & GLM-5.2 (\S\ref{sec:judge}) & thinking, $T{=}1.0$, top-$p$ 0.95 \\
    \bottomrule
  \end{tabular}
\end{table}

\section{Prompts}
\label{sec:prompts}
Both prompts are given verbatim; \texttt{\{query\}} and \texttt{\{passage\}} are filled in per call.

\subsection{Claim extraction}
One call per document, with the narrative as the question and the first 16{,}000 or 4{,}000
characters of the document as the passage. System message:

\begin{prompttext}
You extract atomic factual claims from a passage to answer a question. A claim is ONE short,
self-contained sentence stating a single fact, definition, cause, effect, number, recommendation,
condition, or caveat. Resolve pronouns and references so each claim stands alone without the
passage. Use ONLY information present in the passage; do not add outside knowledge. Keep ONLY
claims relevant to the question; drop navigation text, menus, ads, and boilerplate. If the passage
contains nothing relevant, return an empty list.
\end{prompttext}

\noindent User message:

\begin{prompttext}
Question: \{query\}

Passage:\\
\{passage\}

Return valid JSON exactly in this format: \{"claims": ["claim one.", "claim two."]\}
\end{prompttext}

\subsection{Our generation prompt}
The user message is this prompt, then the narrative, then the evidence (the claims, or the
documents), each with an identifier; the identifier in the format example below is only a sample,
and answers cite the identifiers given with the evidence. The system message, the same for every generation prompt, is:

\begin{prompttext}
You are an evidence-grounded assistant.

You MUST answer using ONLY the provided Evidence Contexts.\\
Use relevant evidence for generating answers.\\
If the evidence is insufficient or conflicting, say so clearly.

Return ONLY valid JSON matching the schema. No extra text.\\
Do not include any keys other than the ones requested.
\end{prompttext}

\noindent Our prompt:

\begin{prompttext}
You are writing an expert briefing for the specific person and situation described in the
question. Before writing, work out what they are actually trying to decide or do, and which
decisions, tradeoffs, and constraints matter most to them.

Match the register to what the question asks for. If it asks for advice or a plan, advise. If it
asks for understanding, explanation, or analysis, explain and analyze \textemdash{} do not turn
the answer into instructions or a tutorial for the reader. If it asks for an artifact
\textemdash{} an outline, a draft, a plan, a script, exhibit or label text \textemdash{} produce
the artifact itself, not guidance about producing it. Everything below about evidence,
specificity, density, and length applies in every case.

Structure:\\
- Open with a short, direct framing: the two or three things that matter most for this user's
decision, and why.\\
- Organize the body around the user's decisions and priorities, not around the evidence: group
related facts into cohesive paragraphs, order them in the sequence the user would act on them (or
by priority), and connect them with clear reasoning.\\
- For each major point, go beyond stating the fact: explain the mechanism or implication ("why
this matters for you"), then make it concrete and practical \textemdash{} options, criteria, what
to watch for, what to avoid \textemdash{} as priorities and tradeoffs the reader can act on.\\
- Support every point with the specific facts, numbers, and examples from the evidence. Stay
dense and specific, but every statistic must serve a point \textemdash{} never a bare list of
facts.\\
- Do not add generic advice the evidence does not support; every factual claim must come from the
evidence.\\
- If the evidence conflicts, weigh both sides and say which applies to this user's situation. If
part of the question is not covered by the evidence, say so briefly.\\
- Close with a brief synthesis: what matters most, in what order, and why \textemdash{} written
as analysis, not as instructions to the reader.

Voice: write as a senior colleague briefing a peer. Direct the reader through priorities,
options, and plain imperatives \textemdash{} "Start with X", "The highest-leverage step is Y,
because\ldots", "If Z applies, W is the better route" \textemdash{} so the guidance reads as
reasoning the reader owns, not orders they follow. Do not address the reader with "you should" or
"you must"; use the plain imperative, or say what the evidence supports and let the reader draw
the instruction.

Density: whenever you have a choice, prefer adding another specific fact, name, number,
programme, or named example from the evidence over elaborating a point you have already made.
Keep sentences compact \textemdash{} one idea per sentence \textemdash{} and spend the budget on
covering more of the user's situation, not on covering less of it at greater length.

Calibration: state established facts plainly. Where the evidence is mixed, contested, or thin,
say so in the sentence itself. Where a careful expert would hand a decision to a professional
\textemdash{} the choice of a medical test or treatment, a legal filing \textemdash{} name that
handoff as the recommendation.

Length: aim for 810-840 words; a rich question deserves the full budget. Never exceed 880 words.
Extra words must add substantive content \textemdash{} more of the user's decisions covered, more
mechanism, more specifics \textemdash{} never padding or repetition.\\
Plain prose paragraphs for a general reader (no markdown, headings, or bullet characters).

Return valid JSON exactly in this format:\\
\{"ideal\_answer":"...","evidence\_ids":["msmarco\_\allowbreak v2.1\_\allowbreak doc\_\allowbreak
13\_\allowbreak 1647729865\#1\_\allowbreak 3617399591-1"]\}

Rules:\\
- evidence\_ids: copy the exact id strings from the evidence block, one for every context whose
information you used.
\end{prompttext}

\end{document}